\documentclass[aps,prb,twocolumn,superscriptaddress,%
  notitlepage,floatfix]{revtex4-2}
\usepackage{graphicx}
\usepackage{dcolumn}
\usepackage{bm}
\usepackage{amsmath,amssymb,amsthm,graphicx, color}
\usepackage{times}
\usepackage{dsfont}
\usepackage{braket}
\usepackage{multirow}
\usepackage[colorlinks,allcolors=blue]{hyperref}
\usepackage[utf8]{inputenc}

\begin{document}
\raggedbottom

\title{Metallic quantum anomalous Hall effect in a topological crystalline
insulator}

\author{Yanmiao Han}
\affiliation{School of Physics, Beihang University, Beijing 102206, China}

\author{Rundong Zhao}
\email[Contact author:\ ]{rdzhao@buaa.edu.cn}
\affiliation{School of Physics, Beihang University, Beijing 102206, China}

\author{Yu-Hao Wan}
\email[Contact author:\ ]{wanyh@stu.pku.edu.cn}
\affiliation{International Center for Quantum Materials and School of Physics,
Peking University, Beijing 100871, China}

\begin{abstract}
The quantum anomalous Hall (QAH) effect is conventionally associated with
globally gapped Chern insulators, in which an integer bulk Chern number
guarantees chiral boundary transport. Recent developments have extended
quantized anomalous Hall responses to gapless and metallic systems, motivating
the search for topological mechanisms that can support integer chiral transport
without a global insulating gap. Here we demonstrate such a mechanism in a
three-dimensional topological crystalline insulator (TCI). The $(001)$ facets
host $C_4$-protected quadratic band touchings (QBTs) with winding number two.
Breaking time-reversal symmetry only on the top facet gaps its QBT and generates
an integer surface Chern response, $\mathcal{C}_{\rm top}=1$, whereas the
opposite $(001)$ facet remains gapless, time-reversal symmetric, and Hall
neutral. The resulting Chern mismatch between the Hall-active top facet and the
trivially gapped side facets enforces chiral hinge channels with unit net
chirality, while the gapless bottom surface keeps the full slab metallic.
Layer-resolved Chern markers, local current distributions, and multiterminal
transport consistently establish this picture. In the presence of dephasing, the
Hall conductivity approaches $e^2/h$ while the longitudinal conductivity remains
finite. Our results show that an integer QAH response can arise from a
surface-Chern mismatch even when the Chern number of the full slab is undefined,
establishing a surface-topological mechanism for quantized Hall transport in a
metallic three-dimensional system.
\end{abstract}

\maketitle

\section{Introduction}\label{sec1}

The quantum anomalous Hall (QAH) effect realizes a quantum Hall state without an
external magnetic field \cite{PhysRevLett.61.2015}. In its conventional form,
time-reversal-symmetry breaking opens a bulk gap with a nonzero Chern number,
and the bulk--edge correspondence produces chiral boundary channels. When the
Fermi level lies inside the gap, the Hall conductance is quantized in units of
$e^2/h$, while longitudinal dissipation is strongly suppressed. The QAH effect
has therefore become a paradigmatic manifestation of band topology and a
promising platform for dissipationless chiral transport and quantum electrical
metrology
\cite{RevModPhys.95.011002,PhysRevLett.113.137201,Okazaki2022QAHStandard}. Since
its original theoretical proposals, QAH physics has been extensively explored in
magnetically doped topological-insulator films, intrinsic magnetic topological
materials, moir\'{e} systems, and other two-dimensional platforms
\cite{yu2010quantized,%
PhysRevLett.101.146802,%
Chang2013QAH,%
doi:10.1126/science.aax8156,%
doi:10.1126/science.aaw3780,%
doi:10.1126/science.aay5533,%
li_quantum_2021,%
mogi2015magnetic,%
chen2020tunable,%
PhysRevB.95.121410,%
PhysRevLett.134.116603,%
PhysRevB.111.L081111,%
cpp8-bgz5,%
5378-2fcs}. These developments have established an insulating bulk as the
canonical setting for quantized anomalous Hall transport.

Recent studies have begun to challenge this paradigm by asking whether QAH
transport can survive in a metallic system
\cite{PhysRevB.108.L241407,8vs2-jvc4,FuZou2022semimetal,r9sx-whxr,dttl-27rf}. In
principle, quantized Hall transport can coexist with dissipative metallic
conduction if the additional metallic states carry longitudinal current without
contributing appreciably to the Hall response. The central difficulty is
therefore not metallicity itself, but the Hall activity of the metallic sector.
In a homogeneous time-reversal-breaking metal, Hall neutrality is generally not
symmetry protected: metallic bands can acquire finite Berry curvature and
generate an additional anomalous Hall response, thereby obscuring or destroying
the quantized contribution from the chiral channels. A key challenge is thus to
realize a metallic bath whose Hall neutrality is enforced by symmetry rather
than obtained through microscopic fine tuning.

A natural way to achieve this is to spatially separate the
time-reversal-breaking topological sector from the time-reversal-preserving
metallic sector. Semimagnetic topological insulators provide a particularly
transparent realization of this idea: one surface of a three-dimensional
topological-insulator film is magnetized and gapped, whereas the opposite
surface remains gapless, locally time-reversal symmetric, and therefore Hall
neutral \cite{Zhou2022semimagnetic,%
mogi2022experimental,%
Zou2023parityinvariant,%
ChenShen2024half,%
FuShen2025halfZ,%
BiFuShen2025metal}. Spatial separation thus solves the Hall-neutrality problem
in a robust manner. However, it also exposes a fundamental obstruction. A single
Dirac surface carries the parity-anomalous half-quantized Hall response, so
gapping only one surface naturally produces a half-integer rather than an
integer Hall conductance \cite{Zou2022halfquantized}. This raises a basic
question: can one retain the symmetry-protected Hall-neutral metallic surface
while promoting the parity-anomalous half Hall response to a full integer QAH
response?

Topological crystalline insulators (TCIs) offer a natural route to overcome this
obstruction. In contrast to ordinary topological insulators, crystalline
symmetries allow their boundary states to exhibit topological structures beyond
the conventional single Dirac cone \cite{Fu2011TCI,AndoFu2015,FangFu2019}. Of
particular interest are $C_4$-symmetric TCI surfaces hosting a quadratic band
touching (QBT), whose low-energy pseudospin texture carries winding number two
\cite{Fu2011TCI,Chong2008,Sun2009QBCP}. When gapped by time-reversal breaking,
such a winding-two surface state can support an integer surface Hall response.
This observation suggests that a TCI may provide the desired setting in which an
integer topological response coexists with a spatially separated,
time-reversal-symmetric metallic surface.

Our previous works examined metallic QAH transport in
two-dimensional ferromagnetic metals \cite{8vs2-jvc4} and
bulk-winding-controlled surface Hall responses \cite{Wan2026chiralparity}.
Here we demonstrate a distinct facet-selective mechanism for integer metallic
QAH transport in a three-dimensional TCI. The parent system hosts QBT surface
states on its top and bottom $(001)$ facets. A time-reversal-breaking
perturbation confined to the top facet gaps its QBT and produces an integer
surface Chern response, whereas the bottom-surface QBT remains gapless,
time-reversal symmetric, and Hall neutral. The resulting mismatch between the
Hall-active top facet and the Hall-trivial side facets enforces chiral hinge
transport with unit net chirality. At the same time, the gapless bottom surface
provides a dissipative metallic channel without contributing an additional Hall
response. The system is therefore metallic, so the Chern number of the full slab
is not defined; nevertheless, it retains an integer chiral transport response.
We establish this picture through surface and hinge spectra, layer-resolved
Chern markers, local current distributions, and multiterminal transport
calculations. In the presence of dephasing, the Hall conductivity approaches
$e^2/h$ while the longitudinal conductivity remains finite, realizing an integer
QAH response in a genuinely metallic three-dimensional system.

The remainder of this paper is organized as follows. Section~\ref{sec2}
introduces the TCI model and its facet-dependent surface structure.
Section~\ref{sec3} establishes the integer surface Chern response, chiral hinge
channel, and boundary current. Section~\ref{sec4} presents the
dephasing-dependent multiterminal transport, and Sec.~\ref{sec5} discusses the
mechanism and summarizes the main conclusions.

\section{Model and platform}\label{sec2}
We adopt the canonical spinless $C_4$-symmetric tight-binding model introduced
by Fu as a minimal lattice realization of a three-dimensional
rotation-protected TCI \cite{Fu2011TCI}. This construction has subsequently
been adopted or generalized in theoretical studies of crystalline topology and
QBT surface states
\cite{Taherinejad2014WCC,ArracheaAligia2014,KobayashiFurusaki2021}.
The tetragonal lattice consists of square-lattice bilayers stacked along the $c$
axis, or $[001]$ direction. Each unit cell contains inequivalent $A$ and $B$
sites,
each carrying a $(p_x,p_y)$ orbital doublet. We neglect spin--orbit coupling, so
time reversal is represented by $\mathcal{T}=K$ with $\mathcal{T}^2=+1$. In the
basis $(A p_x,A p_y,B p_x,B p_y)$, the Bloch Hamiltonian is
\begin{equation}
H(\bm k)=\begin{pmatrix} H^{A}(\bm k) & H^{AB}(\bm k)\\[2pt]
H^{AB\dagger}(\bm k) & H^{B}(\bm k)\end{pmatrix},
\label{eq:bulk}
\end{equation}
with intralayer and interlayer blocks
\begin{align}
H^{a}(\bm k)={}&2t^{a}_{1}\begin{pmatrix}\cos k_x & 0\\ 0 & \cos
k_y\end{pmatrix}
\nonumber\\
&+2t^{a}_{2}\begin{pmatrix}\cos k_x\cos k_y & \sin k_x\sin k_y\\
\sin k_x\sin k_y & \cos k_x\cos k_y\end{pmatrix},
\label{eq:intra}\\
H^{AB}(\bm k)={}&\big[\,t'_{1}+2t'_{2}(\cos k_x+\cos k_y)+t'_{z}e^{ik_z}\big]\,
\mathds{1}_{2}.
\label{eq:inter}
\end{align}

Here $a=A,B$ labels the sublattice. Equation~(\ref{eq:intra}) describes the
$\sigma$-bonding structure of the $p$ orbitals. The direction-selective
amplitude
$t^a_1$ couples $p_x$ along $x$ and $p_y$ along $y$, while $t^a_2$ mixes the
orbitals across next-nearest-neighbor bonds. The interlayer hopping in
Eq.~(\ref{eq:inter}) is orbital independent. We use $t^{A}_{1}=-t^{B}_{1}=-1$,
$t^{A}_{2}=-t^{B}_{2}=-0.5$, $t'_{1}=2.3$, $t'_{2}=0.5$, and $t'_{z}=2$, with
$|t^{A}_{1}|$ setting the energy unit. For this parameter set the bulk spectrum
is
gapped throughout the Brillouin zone and the system is in the nontrivial
crystalline
phase with $\nu_0=1$.

\begin{figure}[htbp]
    \includegraphics[width=1\linewidth]{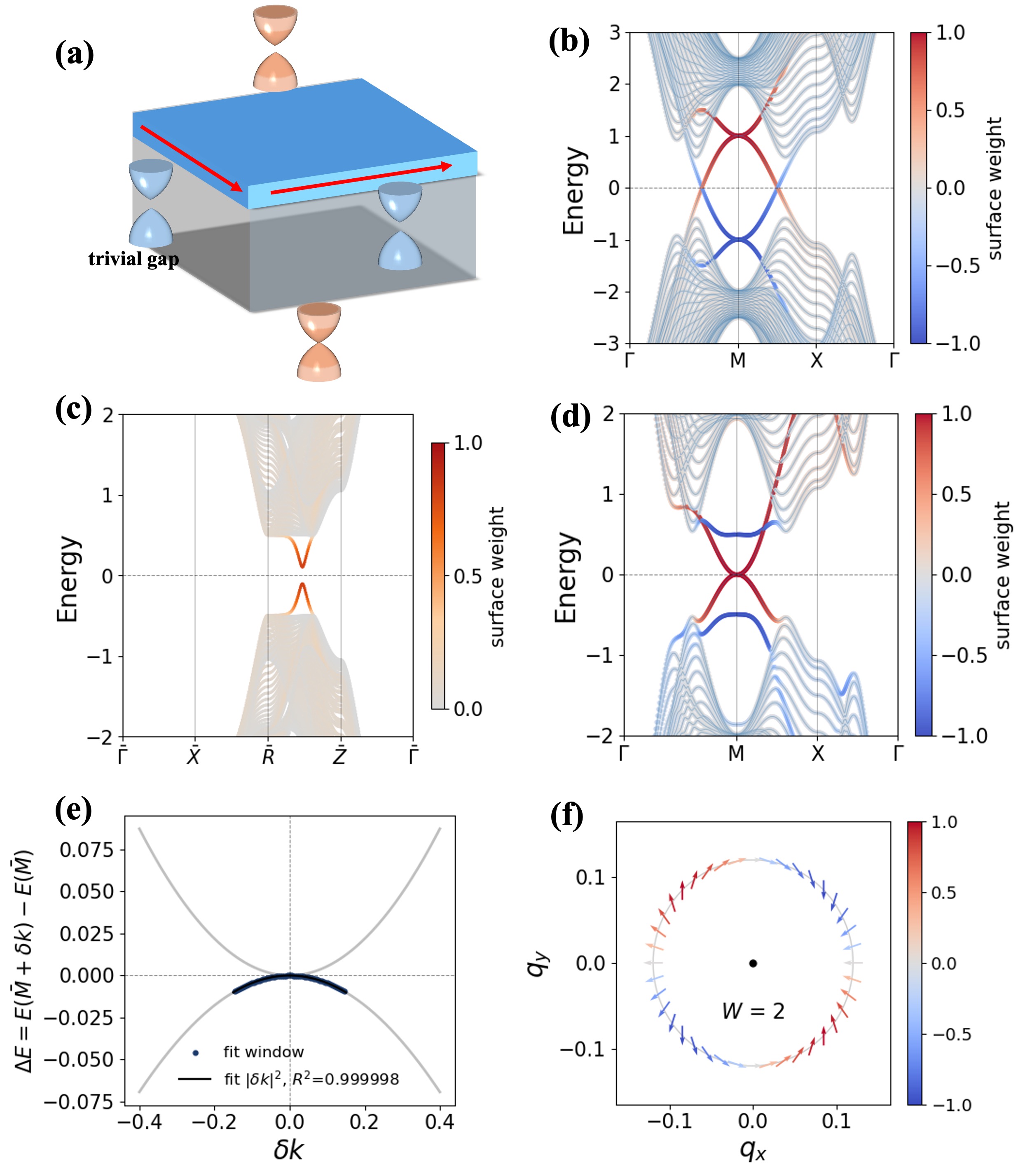}
        \caption{(a) Facet-selective TCI configuration. The blue top region
        denotes the $(001)$ facet on which the time-reversal-breaking term is
        applied, opening a gap at its QBT. The bottom $(001)$ QBT remains
        gapless, the side facets retain topologically trivial gaps, and red
        arrows mark the chiral hinge channel.
        (b) Unperturbed $(001)$-slab spectrum for $N_z=21$.
        (c) Unperturbed $(010)$-slab spectrum.
        (d) $(001)$-slab spectrum for
        $V_{\rm top}=-V_{\rm bottom}\approx-1$ and $m=0.5$ on the top surface.
        Red and blue denote localization on the bottom and top surfaces,
respectively.
        (e) Pristine-surface QBT dispersion along $\bar M+\delta k\,\hat x$ and
        quadratic fit for $|\delta k|\le 0.15$.
        (f) Surface pseudospin $\hat{\bm d}(\bm q)$ on the loop
        $|\bm q|=0.12$ around $\bar M$ for $m_{\rm eff}=0$, showing winding
        number $W=2$.}
        \label{fig1}
\end{figure}

We first construct a slab finite along $[001]$, with $N_z=21$ bilayer cells.
Figure~\hyperref[fig1]{1(b)} shows the corresponding band structure, in which
quadratic surface cones localized on the top and bottom surfaces appear at
$\bar M$ and are centered at different energies. By contrast, a slab finite
along $[010]$ with the same parameters exhibits a finite, topologically trivial
surface gap rather than a gapless surface cone, as shown in
Fig.~\hyperref[fig1]{1(c)}.

Having established the facet-dependent parent spectrum, we now implement the
single-surface time-reversal-breaking configuration introduced above. In the
model, the symmetry-allowed surface mass is $M\tau_y$
\cite{Fu2011TCI}. We confine its lattice realization to the outermost top
bilayer,
\begin{equation}
H_M=m\sum_{a=A,B}\bm c^{\dagger}_{a,N_z}L_z\bm c_{a,N_z},
\qquad
L_z=\begin{pmatrix}0&-i\\ i&0\end{pmatrix},
\label{eq:surface-magnetization}
\end{equation}
where $\bm c_{a,z}=(c_{ap_x,z},c_{ap_y,z})^{T}$ and $L_z=\tau_y$ acts within
the $(p_x,p_y)$ doublet. Since $\mathcal{T}=K$ sends $L_z$ to $-L_z$ while
$[L_z,U_{C_4}]=0$, $H_M$ breaks time reversal but preserves $C_4$. This is the
spinless $p$-orbital representation of the surface-local time-reversal-breaking
term. Analogous $L_z$ terms generate Chern gaps in $p$-orbital QAH
models \cite{Zhang2011pOrbitalQAH}; here we take $m=0.5$.

The two unperturbed QBTs are centered at different energies, so we also apply
orbital-independent scalar potentials $V_{\rm top}\simeq-1$ and
$V_{\rm bottom}\simeq+1$ to the outermost bilayers. These potentials align the
two crossings at the common Fermi energy $E=0$. As shown in
Appendix~\ref{app:ricemele}, they shift the energies of the exponentially
localized $(001)$ surface QBTs without opening a gap or modifying the bulk
Hamiltonian; by locality, the gapped side-surface spectrum away from the hinges
is unchanged.
Electrostatic gating has likewise been used to tune the Fermi level through
surface Dirac states and to control the top and bottom surfaces independently
in topological insulator (TI) films
\cite{Yoshimi2015surfaceGate,Xu2016dualGate}.
Figure~\hyperref[fig1]{1(d)} shows the band structure of the resulting $(001)$
slab.
The surface potentials bring the quadratic surface cones on both facets to the
vicinity of $E=0$. The pristine bottom surface (red) retains a gapless QBT at
$\bar M$, whereas the time-reversal-breaking term opens a gap in the
top-surface QBT (blue) about $E=0$.

Figure~\hyperref[fig1]{1(a)} provides a schematic overview of the resulting
facet-selective configuration. The blue top region denotes the $(001)$ facet on
which the time-reversal-breaking term is applied. This term gaps the
top-surface QBT, while the bottom-surface QBT remains gapless and the side
facets retain their topologically trivial gaps. The red arrows mark the chiral
hinge channel discussed in Sec.~\ref{sec3}. Time-reversal symmetry is broken
globally but remains locally preserved on the bottom and side facets.
Table~\ref{tab:facets} summarizes the resulting division of roles among the
three inequivalent facets.

\begin{table}[htbp]
\caption{The three inequivalent facets of the TCI slab. The top facet
supplies the integer surface Chern number, the side facets the zero-Chern gapped
reference, and the bottom facet the Hall-neutral metallic background.}
\begin{ruledtabular}
\begin{tabular}{llll}
facet & local symmetry & spectrum & response \\
\colrule
top $(001)$ & $C_4$; $\mathcal{T}$ broken & gapped QBT & $\mathcal{C}_{\rm
top}=1$ \\
side $(100)/(010)$ & $\mathcal{T}$; $C_4$ absent & gapped & $\mathcal{C}_{\rm
side}=0$ \\
bottom $(001)$ & $C_4$ and $\mathcal{T}$ & gapless QBT & $\sigma_{xy}{=}0$,
$\sigma_{xx}{\neq}0$ \\
\end{tabular}
\end{ruledtabular}
\label{tab:facets}
\end{table}

Figure~\hyperref[fig1]{1(e)} shows the quadratic dispersion of the slab spectrum
near $\bar M$. A quadratic fit to the numerical bands in this region confirms
that the surface node is a QBT. To resolve its low-energy structure, we project
the full slab Hamiltonian onto the surface subspace.

Defining the in-plane momentum relative to $\bar M$ as
$\bm q=\bm k_{\parallel}-\bar M$, the effective Hamiltonian in the surface
$(p_x,p_y)$ doublet is
\begin{equation}
\begin{split}
H_{\rm top}(\bm q)={}&(E_t+\alpha q^2)\,\tau_0
+\beta\,(q_x^2-q_y^2)\,\tau_z\\
&+\gamma\, q_x q_y\,\tau_x+m_{\rm eff}\,\tau_y ,
\end{split}
\label{eq:kp}
\end{equation}
where $\tau_0$ is the identity and $\bm\tau$ acts in the $(p_x,p_y)$ orbital
doublet. The surface potentials shift the node to the Fermi level, so that
$E_t\simeq0$. Microscopic projection of the tuned slab gives
$\alpha\approx0.05$, $|\beta|\approx0.5$, and $|\gamma|\approx1$.
The time-reversal-breaking surface term generates the projected mass
$m_{\rm eff}\tau_y$. Details of the projection are given in
Appendix~\ref{app:ricemele}.

We first set $m_{\rm eff}=0$. After removing the scalar energy shift, the
pseudospin components are $d_x=\gamma q_xq_y$ and
$d_z=\beta(q_x^2-q_y^2)$. The projected parameters satisfy
$|\gamma|\simeq2|\beta|$. We write
$\bm q=q(\cos\phi_{\bm q},\sin\phi_{\bm q})$, where $\phi_{\bm q}$ is the polar
angle of $\bm q$. With a consistent choice of pseudospin axes and overall sign,
$d_z+i d_x\propto(q_x+i q_y)^2=q^2e^{2i\phi_{\bm q}}$. The pseudospin therefore
winds twice when $\bm q$ encircles $\bar M$ once, with
$W=(1/2\pi)\oint d\phi_{\bm q}\,
\partial_{\phi_{\bm q}}\arg(d_z+i d_x)=2$.
The texture in Fig.~\hyperref[fig1]{1(f)} displays this double winding and
identifies a $W=2$ QBT surface fermion
\cite{Chong2008,Sun2009QBCP,McCann2006}.

At $\bar M$, the QBT is protected by the combined $C_4$ and $\mathcal{T}$
symmetries. The $(p_x,p_y)$ doublet forms a two-dimensional real representation
of $C_4$. Rotation excludes
invariant terms linear in $\bm q$, while spinless time reversal
$\mathcal{T}=K$ forbids the momentum-independent $\tau_y$ mass. The leading
symmetry-allowed splitting is therefore quadratic when both symmetries are
preserved. Breaking time reversal on the top surface allows
$m_{\rm eff}\tau_y$ and gaps the QBT.

For $m_{\rm eff}\neq0$, the traceless part of Eq.~(\ref{eq:kp}) defines
$\bm d(\bm q)=\big(\gamma q_xq_y,\,m_{\rm eff},\,
\beta(q_x^2-q_y^2)\big)$.
At $\bm q=0$, the pseudospin aligns with the $\tau_y$ mass. At larger momentum,
the quadratic terms dominate and retain the winding-two angular texture. The
associated continuum topological charge is
\begin{equation}
\mathcal{Q}_{\rm cont}=\frac{1}{4\pi}\int d^2q\;
\hat{\bm d}\cdot\big(\partial_{q_x}\hat{\bm d}\times\partial_{q_y}\hat{\bm
d}\big)
=\frac{W}{2}\,\mathrm{sgn}(m_{\rm eff}) .
\label{eq:chern}
\end{equation}
For the convention used here, $W=2$ and $m_{\rm eff}>0$, giving
$\mathcal{Q}_{\rm cont}=1$. Thus, gapping a $W=2$ QBT produces an
integer-valued Berry-curvature contribution, twice the half-integer contribution
of a single massive Dirac cone.

The quantity $\mathcal{Q}_{\rm cont}$ characterizes the low-energy node rather
than a Chern invariant of a complete lattice band structure. We therefore turn
to the full slab and calculate the surface Hall response, including both its
magnitude and layer distribution.

\section{Integer surface Chern response and chiral boundary current}\label{sec3}

To evaluate the Hall response of the slab, we calculate the layer-resolved
Chern marker \cite{Wan2026chiralparity}. We define the velocity-matrix elements
as $X_{vc\bm k}=\langle v_{\bm k}|v_x|c_{\bm k}\rangle/(E_{c\bm k}-E_{v\bm k})$
and
$Y_{vc\bm k}=\langle v_{\bm k}|v_y|c_{\bm k}\rangle/(E_{c\bm k}-E_{v\bm k})$,
where $v$ and $c$ denote the occupied and unoccupied slab states, respectively,
at each in-plane momentum $\bm k$.
The Chern marker on layer $l$ is
\begin{equation}
\mathcal{C}(l)=-\frac{4\pi}{N_k}\operatorname{Im}\!\sum_{\bm k}\sum_{v,v',c}
X_{vc\bm k}Y^{*}_{v'c\bm k}\langle v'_{\bm k}|P_l|v_{\bm k}\rangle ,
\label{eq:layerchern}
\end{equation}
where $P_l$ projects onto layer $l$ and $N_k$ is the total number of sampled
momenta. The marker gives the
layer-resolved geometric Hall response,
\mbox{$\sigma_{xy}(l)=(e^2/h)\mathcal{C}(l)$}~\cite{PhysRevB.111.045407}.
Since $\sum_lP_l=I$, summing over all layers yields the clean intrinsic Kubo
Hall response,
$\sigma_{xy}^{\rm int}=(e^2/h)\sum_l\mathcal{C}(l)$.

\begin{figure}[htbp]
    \includegraphics[width=1\linewidth]{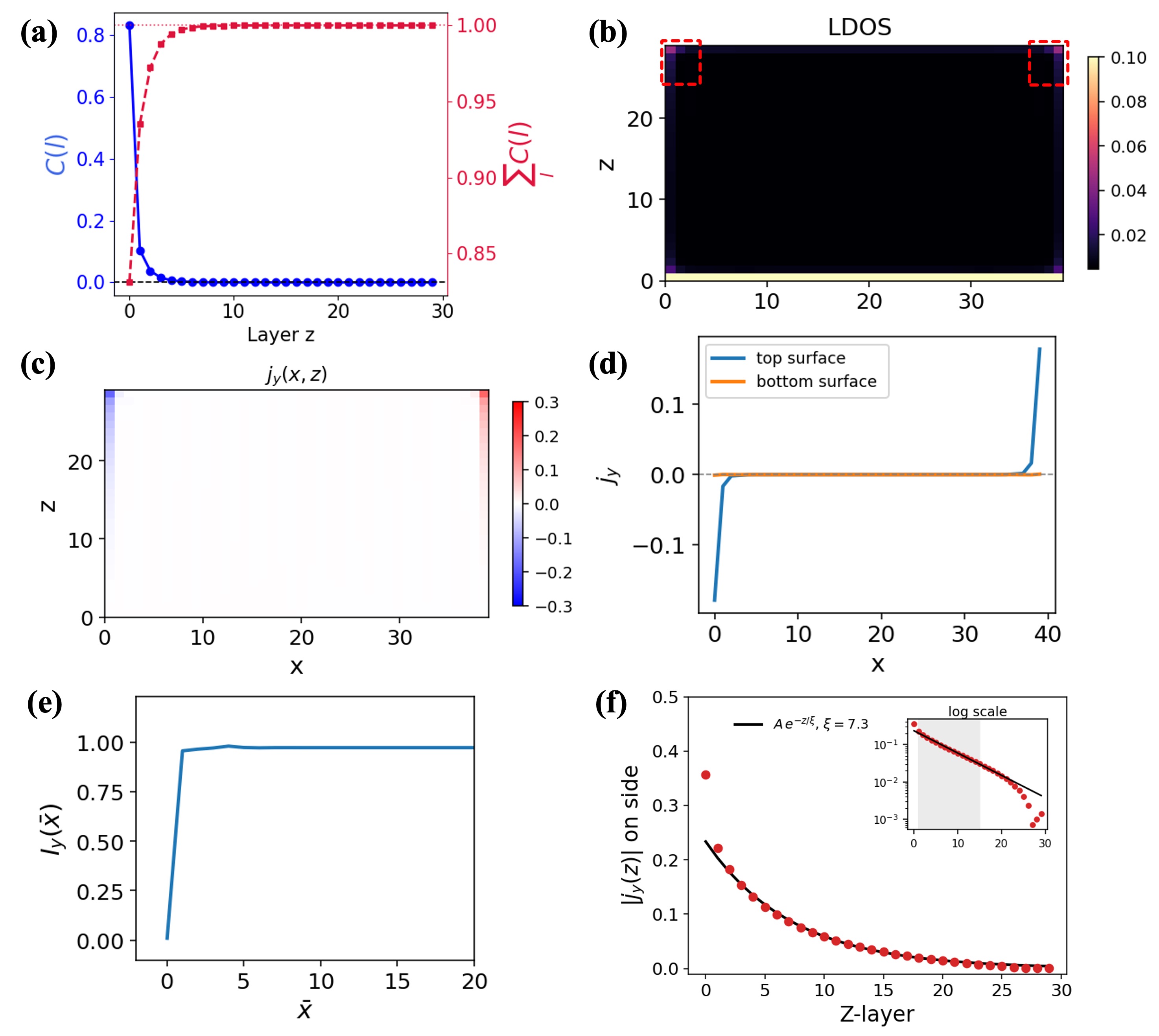}
        \caption{(a) Layer-resolved Chern marker $\mathcal{C}(l)$ (blue) and
        cumulative sum (red) for the $(001)$ slab at $E_F=0$, evaluated on a
        $31\times31$ momentum grid. Layers are counted from the
        time-reversal-breaking top surface.
        (b) Local density of states (LDOS) in the $(x,z)$ cross section.
        (c) Energy-resolved current density $j_y(x,z)$ in the same cross
section.
        (d) Top- and bottom-surface profiles of $j_y$ along $x$.
        (e) Strip-integrated current $I_y(\bar x)$ around one top hinge.
        (f) Side-facet current $|j_y(z)|$ and exponential fit with $\xi=7.3$;
        the inset uses a logarithmic scale.
        Panels (b)--(f) use $E=0.05$, $\eta=0.02$, $L_x=40$, and $L_z=30$;
        $j_y$ and $I_y$ are reported in units of $e/h$.}
        \label{fig2}
\end{figure}

As shown in Fig.~\hyperref[fig2]{2(a)}, $\mathcal{C}(l)$ is concentrated near
the top surface, where time-reversal symmetry is broken, and rapidly decays
toward zero deeper into the slab. The cumulative marker
approaches $\sum_l\mathcal{C}(l)=1$, corresponding to an intrinsic Hall
response close to $e^2/h$.
The layer-resolved result therefore separates the contributions from the two
surfaces. The time-reversal-breaking term gaps the top-surface QBT, producing
an integer Hall response. By contrast, the pristine bottom-surface QBT remains
gapless and retains local $C_4$ and $\mathcal{T}$ symmetries. Time reversal
forces its integrated Berry-curvature contribution, and hence its Hall
response, to vanish. Because the full slab remains gapless, the Chern number of
the full slab is not defined. The value $\mathcal{C}_{\rm top}=1$ instead
characterizes a layer-resolved surface Hall response. The integer response of
the gapped winding-two QBT contrasts with the half-quantized surface response of
semimagnetic TIs
\cite{Zhou2022semimagnetic,mogi2022experimental,
Zou2022halfquantized,FuShen2025halfZ}.

Here, however, the integer response $\mathcal{C}_{\rm top}=1$ resides on a facet
of a three-dimensional, globally gapless system rather than in an isolated
two-dimensional Chern insulator. We therefore ask whether it is accompanied by
a chiral hinge channel and its associated boundary current. At $E=0.05$, within
the top-surface gap, Fig.~\hyperref[fig2]{2(b)} shows that the local density of
states is concentrated on the metallic bottom surface and at the two hinges
adjoining the top surface. The gapped side facets carry negligible spectral
weight. The finite density of states at the top hinges provides spectral
evidence for hinge-localized states, while the bottom-surface signal reflects
the gapless QBT.

To determine whether these hinge states carry a chiral current, we consider a
slab that is periodic along $y$ and finite along $x$, with $\bm r=(x,z)$
labeling its cross section. The retarded Green's function is
$G^{R}_{k_y}(E;\bm r,\bm r')=
\langle\bm r|(E-H(k_y)+i\eta)^{-1}|\bm r'\rangle$, where $\eta$ is a small
broadening. The local density of states is
$\rho(E,\bm r)=-(1/\pi)\int_{-\pi}^{\pi}(dk_y/2\pi)\,
\operatorname{Im}\operatorname{Tr}G^{R}_{k_y}(E;\bm r,\bm r)$.
The energy-resolved current density along $y$ is
\cite{Wan2024quarter}
\begin{equation}
j_y(E,\bm r)=-\frac{e}{\pi h}\int_{-\pi}^{\pi}\!dk_y\,
\operatorname{Im}\operatorname{Tr}\!\left[
\frac{\partial H(k_y)}{\partial k_y}
G^{R}_{k_y}(E;\bm r,\bm r)\right],
\label{eq:jy}
\end{equation}
where the trace runs over the internal orbital degrees of freedom. We set the
lattice constants to unity and report both $j_y$ and its spatial integral
$I_y$ in units of $e/h$.
Figure~\hyperref[fig2]{2(c)} shows that the current density is concentrated at
the
two top hinges and decays into the gapped side facets. The two hinges carry
currents in opposite directions along $y$, forming a circulating boundary
current around the top facet. As shown in Fig.~\hyperref[fig2]{2(d)}, the
bottom-surface current cancels after summing the time-reversed contributions
at $k_y$ and $-k_y$. The top-surface current instead forms two oppositely
directed boundary peaks that decay rapidly toward the interior along $x$.

We further examine the quantization and spatial confinement of this boundary
current through the strip-integrated current
$I_y(\bar x)=\int dz\int_0^{\bar x}dx\,j_y(x,z)$.
Figure~\hyperref[fig2]{2(e)} shows that $I_y(\bar x)$ rapidly approaches a
near-unity plateau once the integration region contains one hinge, demonstrating
one unit of chiral current. Figure~\hyperref[fig2]{2(f)} further shows that the
side-facet current follows $Ae^{-z/\xi}$, with $\xi=7.3$, confirming its
exponential confinement below the top hinge. By contrast, a semimagnetic TI
does not support an isolated chiral boundary current, and its boundary current
exhibits a power-law decay
\cite{Zou2022halfquantized,Zou2023parityinvariant}. These results establish
that the TCI supports an exponentially localized chiral hinge
channel despite the coexistence of the metallic bottom surface.

Within the common top- and side-facet gap, these numerical
results can be understood in terms of the mismatch between the
surface Chern numbers of adjacent facets. Each top hinge joins the gapped,
time-reversal-breaking $(001)$ top facet to a trivially gapped
$(100)$ side facet. On the top facet, the time-reversal-breaking term gaps the
$C_4$-protected QBT. Its $W=2$ pseudospin winding provides the low-energy
origin of the integer Hall response, while the layer-resolved slab calculation
fixes $\mathcal{C}_{\rm top}=1$. The adjacent side facet lacks the $C_4$
rotation that protects the QBT and therefore has a finite, topologically
trivial gap.
Its surface theory nevertheless retains local time reversal, so the Berry
curvature obeys $\Omega(\bm k)=-\Omega(-\bm k)$ and integrates to zero over the
surface Brillouin zone (SBZ), giving $\mathcal{C}_{\rm side}=0$.
Figure~\hyperref[fig1]{1(c)} shows the corresponding side-surface gap
$\Delta_{\rm side}\approx0.2$.

Each top hinge is therefore a Chern interface between two gapped facets with
different surface Chern numbers. Under an electric field $\mathcal{E}$ along
the hinge, facet $i$ carries a transverse Hall current
$j_i^\perp=\mathcal{C}_i(e^2/h)\mathcal{E}$, whose inflow or outflow direction
is set by the facet orientation. Because the side-facet Hall response vanishes,
the transverse Hall current from the top facet remains uncompensated and must
be carried by a one-dimensional chiral hinge channel. The resulting net
chirality is
\begin{equation}
N_R-N_L=\mathcal{C}_{\rm top}-\mathcal{C}_{\rm side}=1 .
\label{eq:mismatch}
\end{equation}
The surface-Chern mismatch fixes the unit net chirality of the chiral hinge
channel, while the two facet gaps set its transverse decay lengths
\cite{JackiwRebbi1976,Hatsugai1993,Sitte2012,PhysRevB.98.245117}. The bottom
facet remains metallic but Hall neutral under local time reversal, so it does
not change the channel count even though it keeps the slab globally gapless.
Within the common top- and side-facet gap, the chiral hinge channel nevertheless
remains exponentially localized at the top hinge. This distinguishes our
mechanism from that of a semimagnetic TI, where a gapped surface meets extended
gapless Dirac surfaces. In that case, the half-quantized Hall response is
accompanied by a boundary current that decays as a power law into the metallic
surface \cite{Zou2022halfquantized,Zou2023parityinvariant}.

Beyond the side-facet gap, states with substantial upper-hinge
weight remain visible in the nanoribbon spectrum, while propagating side-facet
states are present and the top facet remains gapped. In this regime, an
insulating side-facet Chern number at $E_F$ is no longer defined, so the integer
Chern-difference argument in Eq.~(\ref{eq:mismatch}) does not directly apply.
Nevertheless, the layer-resolved Hall response retains its unit total within
numerical precision at the tested energies in the side-metal/top-gap window.
The total becomes noninteger at the tested energy in the bulk bands.
The independent time-reversal-symmetric side facet remains Hall neutral even
when metallic. The corresponding nanoribbon spectrum and layer Hall comparison
are presented in
Appendix~\ref{app:side_metal}.

\section{Transport: dephasing-stabilized metallic QAH response}\label{sec4}

Within the common top- and side-facet gap, the preceding analysis
establishes an exponentially localized chiral hinge
channel that coexists with a gapless, Hall-neutral bottom surface. We now turn
to transport and ask whether its unit chiral contribution can be isolated from
the reciprocal metallic background, and how the resulting transport response
evolves under dephasing. Transport is calculated with the multiterminal
Landauer--B\"uttiker formalism
\cite{lambert_multi-probe_1993,PhysRevB.84.075416}, in which the current of lead
$n$
is
\begin{equation}
I_n=\frac{e^2}{h}\sum_{m\neq n}\left(T_{mn}V_n-T_{nm}V_m\right),
\label{eq:lb}
\end{equation}
where $V_n$ is the voltage of lead $n$ and $T_{mn}$ the transmission coefficient
from lead $n$ to lead $m$, evaluated at the Fermi energy $E$ as
\begin{equation}
T_{mn}={\rm Tr}\!\left[\Gamma_m G^R\Gamma_n G^A\right].
\label{eq:caroli}
\end{equation}
Here $G^R(E)=[E-H_{\rm C}-\sum_n\Sigma_n^R]^{-1}$ is the retarded Green's
function
of the central slab, $G^A=(G^R)^\dagger$, and
$\Gamma_n=i(\Sigma_n^R-\Sigma_n^{R\dagger})$ is the lead linewidth
\cite{Wan2026chiralparity,r9sx-whxr}. In the wide-band limit, lead $n$
contributes
$\Sigma_n^R=-i\gamma_n/2$ on its contact sites. The four-terminal geometry
counts
net chiral channels in the coherent limit. The six-terminal Hall bar evaluates
the
conductivity tensor in the presence of dephasing.

\begin{figure}[htbp]
    \includegraphics[width=1\linewidth]{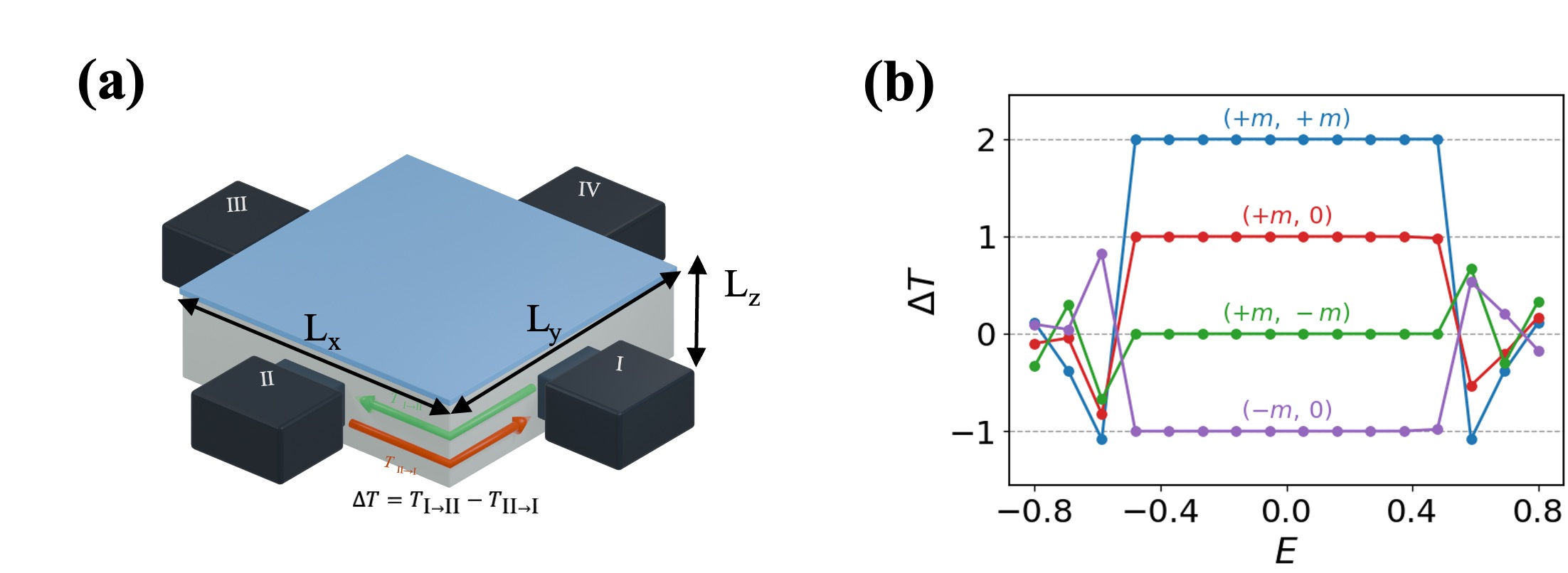}
        \caption{(a) Four-terminal TCI slab
        ($L_x\times L_y\times L_z=40\times40\times11$) with wide-band leads
I--IV.
        The adjacent-lead transmission asymmetry is
        $\Delta T=T_{\rm I\to II}-T_{\rm II\to I}$.
        (b) $\Delta T(E)$ for four surface-mass configurations
        $(m_{\rm top},m_{\rm bottom})$. The plateaus at $2$, $1$, $0$, and $-1$
        give the corresponding net chiral-channel counts.}
        \label{fig3}
\end{figure}

Figure~\hyperref[fig3]{3(a)} shows the four-terminal device, which contains
$L_x\times L_y\times L_z=40\times40\times11$ cells.
Wide-band leads I--IV with $\gamma=1$ contact its four side surfaces. We measure
the hinge chirality through the adjacent-lead transmission asymmetry
\cite{Wan2026chiralparity}
\begin{equation}
\Delta T=T_{\rm I\to II}-T_{\rm II\to I},
\label{eq:dt}
\end{equation}
which removes the reciprocal metallic background and counts the net chiral
channels. Figure~\hyperref[fig3]{3(b)} shows that, for the single-surface
time-reversal-breaking configuration
$(+m,0)$, $\Delta T(E)$ is quantized to unity throughout the gap. The
result identifies one chiral hinge channel superimposed on reciprocal metallic
transmission.

The surface-mass configurations $(+m,+m)$, $(+m,0)$, $(+m,-m)$, and $(-m,0)$
yield $\Delta T=2,1,0,-1$, respectively. These values match the net
surface-Chern contribution of the gapped facets. The Hall-neutral bottom metal
in $(\pm m,0)$ contributes only reciprocal transmission.

\begin{figure}[htbp]
    \includegraphics[width=1\linewidth]{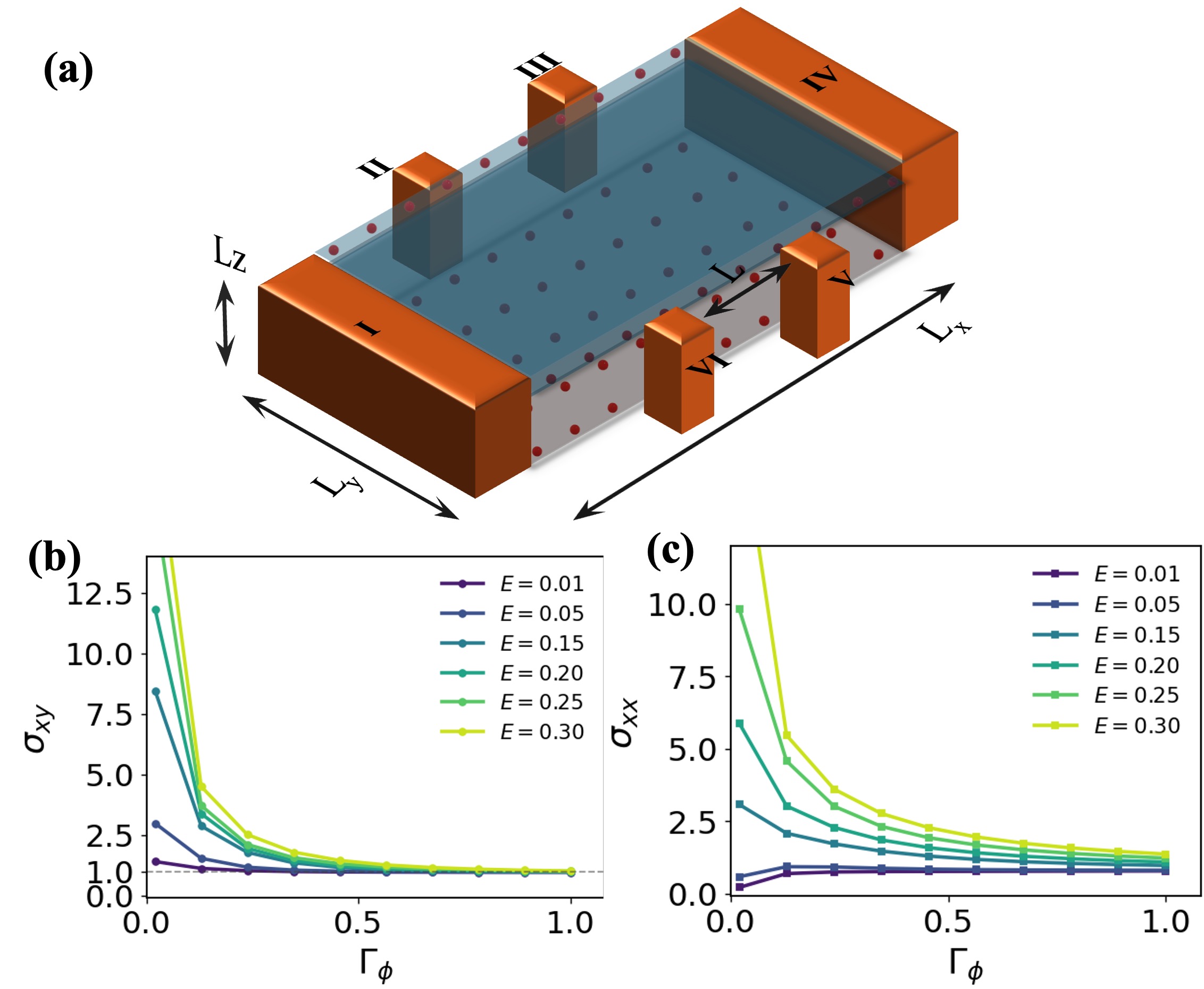}
        \caption{(a) Six-terminal Hall bar
        ($L_x\times L_y\times L_z=240\times80\times11$), with the
        time-reversal-breaking term confined to the top facet. Leads I and IV
        are the source and drain; II, III, V, and VI are voltage probes, with
        longitudinal spacing $L$. Red dots denote virtual B\"uttiker probes of
        strength $\Gamma_\phi$ on the bottom and side surfaces.
        (b) Hall conductivity $\sigma_{xy}$ and (c) longitudinal conductivity
        $\sigma_{xx}$, in units of $e^2/h$, versus $\Gamma_\phi$ for the six
Fermi
        energies shown within the top-surface gap. With increasing dephasing,
        $\sigma_{xy}$ approaches unity while $\sigma_{xx}$ remains finite.}
        \label{fig4}
\end{figure}

Having established the chiral-channel count from the four-terminal transmission
asymmetry $\Delta T$, we now use a six-terminal Hall bar to examine the metallic
Hall response in the presence of dephasing. Figure~\hyperref[fig4]{4(a)} shows
this
device, which contains
$L_x\times L_y\times L_z=240\times80\times11$ cells, with the
time-reversal-breaking term confined to the top facet. Leads I and IV with
$\gamma=1$ cover the end faces and act as source and drain. Four physical
voltage probes with $\gamma=0.3$ contact the side facets; probes II and III are
separated by $L$ on one side, while V and VI are placed opposite them.
We place virtual probes on the metallic facets to model
phase relaxation of their conducting states.
Dephasing is modeled independently by virtual B\"uttiker probes of strength
$\Gamma_\phi$, with
$\Sigma_v^R=-i\Gamma_\phi/2$. The virtual probes cover every second site on the
bottom surface and along the full height of the side facets. Electrons entering
a
virtual probe are reinjected with randomized phase but conserved particle number
\cite{PhysRevB.77.115346,r9sx-whxr,LiuSun2024dephasing}.

We solve Eq.~(\ref{eq:lb}) with $V_{\rm I}=V$, $V_{\rm IV}=0$, and $I_n=0$ for
all voltage and virtual probes. The solution gives the source--drain current
$I=I_{\rm I}=-I_{\rm IV}$ and all probe voltages. The resistivities are
$\rho_{xx}=[(V_{\rm II}-V_{\rm III})/I](W_{\rm eff}/L)$ and
$\rho_{xy}=(V_{\rm II}-V_{\rm VI})/I$. Here
$W_{\rm eff}=L_y+2(L_z-1)-1$ is the width of the unfolded bottom and side
conducting sheet. Because longitudinal transport remains dissipative, the
conductivities follow from inversion of the resistivity tensor
\cite{Zhou2022semimagnetic,r9sx-whxr},
\begin{equation}
\sigma_{xy}=\frac{\rho_{xy}}{\rho_{xx}^2+\rho_{xy}^2},\qquad
\sigma_{xx}=\frac{\rho_{xx}}{\rho_{xx}^2+\rho_{xy}^2}.
\label{eq:invert}
\end{equation}

Figure~\hyperref[fig4]{4(b)} shows $\sigma_{xy}$ for six Fermi energies within
the
top-surface gap. At weak dephasing, the curves depend strongly on energy and
deviate substantially from $e^2/h$, especially at higher energies. As
$\Gamma_\phi$ increases, all six curves approach $e^2/h$.
Figure~\hyperref[fig4]{4(c)} shows that $\sigma_{xx}$ remains finite: the
higher-energy curves decrease with $\Gamma_\phi$, whereas the low-energy curves
initially increase and then saturate.

The stronger energy dependence at weak dephasing reflects the participation of
the metallic facets. Within the side-facet gap, extended metallic states reside
primarily on the bottom surface; at higher energies, propagating side-facet
states
also contribute. The virtual probes therefore cover both the bottom and side
facets. Because these facets preserve local time reversal and have no intrinsic
Hall response, dephasing suppresses their coherent contribution without
introducing a counter-propagating topological channel
\cite{8vs2-jvc4,r9sx-whxr}. In the dephasing range of Fig.~\hyperref[fig4]{4},
the device approaches a
locally diffusive regime with
\begin{equation}
\sigma_{xy}\to 1\,\frac{e^2}{h},\qquad \sigma_{xx}\neq 0 ,
\end{equation}
with an energy-dependent finite $\sigma_{xx}$ set by the metallic carrier
density.
Dephasing thus exposes the quantized chiral contribution without eliminating
longitudinal conduction. This is the integer counterpart of the
dephasing-stabilized half-quantized response in a semimagnetic TI
\cite{Zhou2022semimagnetic}. The simultaneous convergence of $\sigma_{xy}$ to
$e^2/h$ and persistence of finite $\sigma_{xx}$ identifies the metallic QAH
transport regime \cite{8vs2-jvc4}.

Within the plateau regime, the transport response varies only
weakly over the slab thicknesses examined in
Appendix~\ref{app:transport_checks}.
The appendix also discusses the physical motivation for the probe arrangement
and tests changes in probe density and bottom-only dephasing.
Appendix~\ref{app:bottom_disorder} examines the effect of
surface-potential detuning and bottom-surface Anderson disorder, and discusses
facet-selective magnetic control and the stability conditions for a
conducting, approximately Hall-neutral bottom surface.

\section{Discussion and conclusions}\label{sec5}

We establish a metallic quantum anomalous Hall response governed by an integer
difference between the surface Chern numbers of adjacent gapped facets. In the
spinless Fu TCI model \cite{Fu2011TCI}, a time-reversal-breaking term gaps the
top-surface QBT and gives $\mathcal{C}_{\rm top}=1$, whereas the
trivially gapped side facets have $\mathcal{C}_{\rm side}=0$. The
resulting $\Delta\mathcal{C}=1$ enforces a chiral hinge channel with unit net
chirality. Meanwhile, the pristine bottom QBT retains local $C_4$ and
$\mathcal{T}$ symmetry and remains a Hall-neutral metal. Layer-resolved Chern
markers, local currents, and multiterminal transport show that the chiral hinge
channel remains exponentially localized despite the gapless slab spectrum and
finite longitudinal conduction.

This integer response differs from the half-quantized response of a semimagnetic
TI \cite{Zhou2022semimagnetic,mogi2022experimental}. In that system, a gapped
Dirac surface and extended gapless surface states jointly produce the half
quantum, and the associated boundary current decays algebraically into the
metallic surface \cite{Zou2022halfquantized,Zou2023parityinvariant}. Here, by
contrast, the integer surface-Chern mismatch between two adjacent gapped facets
produces an exponentially localized chiral hinge channel, while the gapless
bottom QBT contributes only Hall-neutral metallic transport.
The transport calculations resolve these chiral and metallic contributions.
The four-terminal transmission asymmetry removes the reciprocal metallic
background and gives a unit chiral-channel count. In the six-terminal device,
dephasing suppresses coherent transport through the Hall-neutral facets, driving
$\sigma_{xy}$ toward $e^2/h$ while $\sigma_{xx}$ remains finite. Because the
full slab is gapless, the Chern number of the full slab is not defined. The
observed quantization instead characterizes a metallic transport response.

The central advance is a microscopic mechanism in which the
chiral hinge channel and the metallic background arise from different facets
of the same TCI. In the present model, the selected pair of
facets hosts symmetry-protected winding-two QBTs, while the adjoining side
facets remain gapped. Gapping one QBT
facet with a time-reversal-breaking term produces an integer surface Chern
response, whereas the opposite facet remains a Hall-neutral metal.
Within the common top- and side-facet gap, the surface-Chern
mismatch protects the chiral hinge channel as long as the adjacent facet gaps
remain open.
Dephasing modifies the transport of the metallic background,
while the hinge channel already exists in the coherent system.
Beyond the side-facet gap, time-reversal symmetry still
enforces zero intrinsic Hall response for the independent nonmagnetic
side facet.

A material realization of the proposed metallic QAH mechanism
requires a magnetic top facet with an integer Hall response,
gapped Hall-neutral side facets, and a gapless metallic bottom surface.
SnTe offers a candidate platform: its $(001)$ surface hosts four
mirror-protected Dirac cones that can collectively generate a nonzero
integer surface Hall response when suitable magnetic masses open a
common gap at the chemical potential
\cite{Hsieh2012SnTe,Fang2014largeChern}.
Uniaxial strain along $[110]$ can gap the $(100)$ and $(010)$ surfaces
while preserving the mirror symmetries
protecting the $(001)$ surface states \cite{Schindler2018HOTI}.
Combining this nonmagnetic structural control with magnetic proximity
confined to the top facet could provide the required facet selectivity.
Proximity-induced magnetism at SnTe/EuS interfaces provides an experimental
precedent for interfacial magnetic control \cite{Assaf2015SnTeEuS}.
With its protecting symmetries intact and sufficient decoupling from the
magnetic interface, the bottom facet can remain gapless and approximately
Hall neutral. The same strain configuration can also support helical
hinge modes \cite{Schindler2018HOTI}; their evolution under selective
top-surface magnetization must be included in a material-specific
transport analysis. Together, these ingredients suggest a route toward extending
the metallic QAH mechanism to SnTe-based heterostructures.

\section*{ACKNOWLEDGMENTS}
This work was supported by the National Natural Science Foundation of China
(Grant Nos. 12474057, 12104028, 124B2069 and 12374034), the National Key R and D
Program of China (Grant No. 2024YFA1409002), the Innovation Program for Quantum
Science and Technology (Grant
No. 2021ZD0302403), and the Fundamental Research Funds for the Central
Universities. The computational resources were supported by the High-Performance
Computing Platform of
Beihang University and Peking University.

\appendix

\section{Surface-state solution and projection}
\label{app:ricemele}

For a $(001)$ slab, the intracell hopping at fixed in-plane momentum is
$w(\bm k_\parallel)=t'_1+2t'_2(\cos k_x+\cos k_y)$. At
$\bar M=(\pi,\pi)$, $H^{A,B}(\bar M)=\pm\varepsilon_A\mathds{1}_{2}$ and
$w_0\equiv w(\bar M)=t'_1-4t'_2=0.3$, with
$\varepsilon_A=-2t^{A}_{1}+2t^{A}_{2}=1$. The orbital sectors decouple, and
each forms a Rice--Mele chain with on-site energies $\pm\varepsilon_A$ and
hoppings $w_0$ and $t'_z=2$ \cite{RiceMele1982}.

For the semi-infinite top termination, let $d=0$ denote the boundary cell and
let $d$ increase into the slab. The exact $A$-sublattice ansatz
$|\psi_{\rm top}\rangle=\sum_{d\geq0}a_d|A,d\rangle\otimes\chi$ obeys
$H^{A}(\bar M+\bm q)\chi=E\chi$, while its $B$-sublattice equations give
\begin{equation}
a_{d+1}=-\frac{w(\bar M+\bm q)}{t'_z}\,a_d .
\label{eq:rmrecursion}
\end{equation}
It is normalizable when $|w(\bar M+\bm q)/t'_z|<1$. At $\bar M$, the decay
factor is $|w_0/t'_z|=0.15$, and the top and bottom end-state energies are
$+\varepsilon_A=1$ and $-\varepsilon_A=-1$, respectively. Each is a
$(p_x,p_y)$ doublet. For a finite $N_z=21$ slab, the single-sublattice form
receives corrections of scale $|w_0/t'_z|^{N_z-1}$, which are negligible.

Within its normalizable momentum range, the bare semi-infinite top surface is
described exactly by $H_{\rm surf}(\bm q)=H^A(\bar M+\bm q)$. Expanding around
$\bar M$ gives
\begin{equation}
\alpha_0=\frac{t^{A}_{1}}{2}-t^{A}_{2},\qquad
\beta_0=\frac{t^{A}_{1}}{2},\qquad
\gamma_0=2t^{A}_{2},
\label{eq:kpcoeffs}
\end{equation}
in the notation of Eq.~(\ref{eq:kp}). Here $t^{A}_{1}=2t^{A}_{2}$, giving
$\alpha_0=0$, $\beta_0=-0.5$, and $\gamma_0=-1$. Hence
$d_z+i d_x=(t^{A}_{1}/2)(q_x+iq_y)^2$ has winding number $W=2$. A real orbital
basis rotation reverses the signs of both $\beta_0$ and $\gamma_0$ without
changing the winding or Hall response; Eq.~(\ref{eq:kp}) uses
$\beta,\gamma>0$.

At the working point, opposite surface potentials
$V_{\rm top,bottom}\simeq\mp1$ align both QBTs with $E_F=0$ and weakly admix
the opposite sublattice. Together with
$w(\bar M+\bm q)=w_0+t'_2q^2+O(q^4)$, the full slab projection generates
the $\alpha q^2\tau_0$ term of Eq.~(\ref{eq:kp}) and weakly renormalizes
$\beta$ and $\gamma$.
The scalar term leaves the eigenvectors, winding, and direct mass gap at
$\bm q=0$ unchanged, but controls particle--hole asymmetry and can affect the
indirect gap.

The time-reversal-breaking term acts on the same outermost top bilayer. Its
projection is $m_{\rm eff}\tau_y$, with $m_{\rm eff}=Z_m m\simeq m$ because
the surface weight $Z_m$ in that bilayer is close to unity. The direct gap
$\Delta_{\rm top}\simeq2|m_{\rm eff}|$ agrees with
Fig.~\hyperref[fig1]{1(d)}. The scalar potentials preserve $C_4$ and
time-reversal symmetry, so they cannot split the doublet at $\bar M$. Their
surface locality also leaves the bulk and the side-surface Hamiltonian far
from the hinges unchanged.

The analytic end states explain the surface energies and localization, but
not their topological protection. The latter follows from the nontrivial bulk
index $\nu_0=1$, together with $C_4$ rotation and spinless time-reversal
symmetry \cite{Fu2011TCI}.

\section{Dependence on slab thickness and virtual-probe density}
\label{app:transport_checks}

We examine the dependence of multiterminal transport on
slab thickness and virtual-probe density, keeping the Hamiltonian
parameters and physical lead couplings fixed. The conductivities are
extracted using the procedure in Sec.~\ref{sec4}, with the geometry of each
device
taken into account.

\subsection{Slab thickness}

We first test whether the transport response obtained for
$L_z=11$ remains stable as the slab thickness increases. This thickness is
comparable to the side-facet current-decay length $\xi\simeq7.3$ extracted in
Fig.~\hyperref[fig2]{2(f)}. Finite wavefunction overlap between the hinge state
and the bottom surface may remain, but such overlap does not necessarily
destroy chiral transport. We assess finite-size sensitivity by varying
$L_z$ at fixed in-plane dimensions. We examine both the coherent
four-terminal transmission asymmetry and the six-terminal conductivities
in the presence of dephasing.

\begin{figure}[t]
    \centering
    \includegraphics[width=\linewidth]{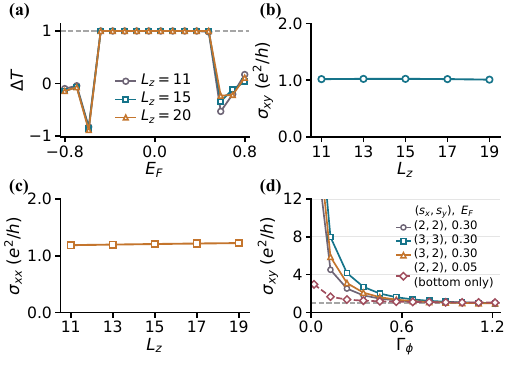}
    \caption{Dependence on slab thickness and virtual-probe
    density. (a) Four-terminal transmission asymmetry $\Delta T(E_F)$ for
    $L_x=L_y=40$ and $L_z=11,15,20$. (b) Hall conductivity $\sigma_{xy}$ and
    (c) longitudinal conductivity $\sigma_{xx}$ versus $L_z$ for $L_x=240$,
    $L_y=80$, $E_F=0.2$, and $\Gamma_\phi=0.8$.
    (d) Hall conductivity versus per-probe coupling $\Gamma_\phi$ in a
    $240\times80\times11$ device. Legend entries give the bottom-surface
    spacings $(s_x,s_y)$ along $x,y$ and $E_F$. Solid curves at $E_F=0.30$
    include bottom and side probes; the dashed curve at $E_F=0.05$
    uses bottom probes only. All spacings are in lattice units.
    The horizontal gray dashed line marks $\sigma_{xy}=e^2/h$.}
    \label{fig:transport_checks}
\end{figure}

Figure~\hyperref[fig:transport_checks]{5(a)} compares the
coherent four-terminal transmission asymmetry for $L_z=11,15,20$ at fixed
$L_x=L_y=40$. The near-unit $\Delta T$ plateau persists as the thickness
increases. The curves nearly overlap within the plateau region, while
differences remain outside it.

Figures~\hyperref[fig:transport_checks]{5(b,c)} show the
six-terminal conductivities for $L_z=11,13,15,17,19$, with $L_x=240$,
$L_y=80$, $E_F=0.2$, and $\Gamma_\phi=0.8$. The virtual-probe spacings are
fixed, and the physical contacts span the full slab height. Both
conductivities remain nearly unchanged as $L_z$ increases from 11 to 19:
$\sigma_{xy}$ remains nearly quantized at $e^2/h$, while $\sigma_{xx}$
remains finite. Together, these results show that the near-unit
transmission plateau and metallic Hall response persist over the tested
slab thicknesses.
This stability is compatible with a finite wavefunction overlap between
the hinge state and the bottom surface.

\subsection{Virtual-probe density and coverage}
\label{app:probe_density}

We place virtual probes on the metallic facets to model phase relaxation
of their conducting states. Within the energy range studied, the gapped
top-facet interior has no propagating states and contributes negligibly
to dissipative transport. Extended metallic states reside on the bottom
surface and, above the side-facet gap, also on the side facets.
We therefore use bottom-and-side probe coverage in Sec.~\ref{sec4}.

B\"uttiker probes absorb and incoherently reinject carriers, with zero
net probe currents ensuring charge conservation \cite{Buttiker1986}.
Such probes have been used on gapless bottom and side surfaces in
semimagnetic TIs \cite{Zhou2022semimagnetic}, in metallic QAH systems
\cite{8vs2-jvc4}, and in quantum Hall interferometers
\cite{LiuSun2024dephasing}.

To test the density dependence, we compare bottom-surface spacings
$(s_x,s_y)=(2,2),(3,3),(3,2)$ at $E_F=0.30$ in a
$240\times80\times11$ device. Here $s_x$ and $s_y$ denote the spacings
along the bottom-surface $x$ and $y$ directions, in lattice units.
The side-probe spacing remains fixed at 2 lattice units.
The device geometry, Hamiltonian, physical electrodes, and conductivity
extraction are unchanged across these three configurations.

Since $\Gamma_\phi$ is the coupling of each probe, changing the density
changes the overall phase relaxation even at fixed $\Gamma_\phi$.
Figure~\hyperref[fig:transport_checks]{5(d)} shows that all three
configurations yield a nearly quantized Hall plateau, while
$\sigma_{xx}$ remains finite. The coupling needed to reach this regime
depends on the bottom-probe density.

At $E_F=0.05$, the extended metallic states reside only on the bottom
surface, so we test bottom-only dephasing with $(s_x,s_y)=(2,2)$.
The dashed curve in Fig.~\hyperref[fig:transport_checks]{5(d)} again
approaches a nearly quantized Hall response while retaining finite
longitudinal conductivity.

\section{Nanoribbon spectrum and Hall response beyond the side-facet gap}
\label{app:side_metal}

To complement the discussion in Sec.~\ref{sec3}, this appendix compares
the nanoribbon spectrum, LDOS, and intrinsic Hall response across the
energy regimes distinguished there.

\begin{figure*}[t]
    \centering
    \includegraphics[width=\textwidth]{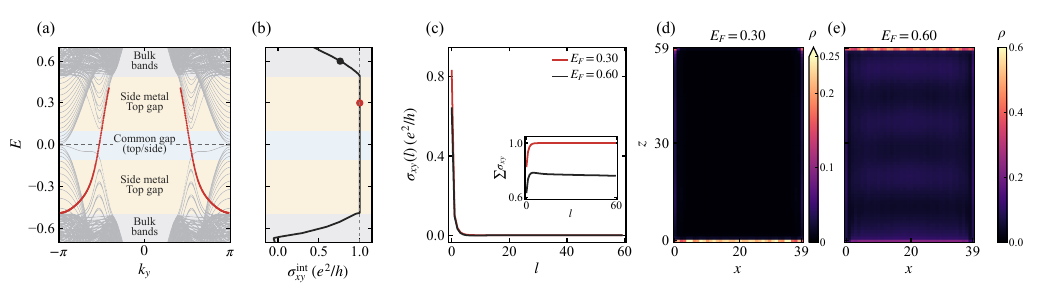}
    \caption{Spectrum, intrinsic Hall response, and LDOS
    beyond the side-facet gap. (a) Spectrum for $L_x\times L_z=40\times60$.
    Red points mark the two upper-hinge branches crossing $E=0$.
    (b) Clean intrinsic Hall conductivity versus $E_F$, with the energy
    axis aligned with (a). In both panels, pale blue, cream, and gray
    denote the common top/side gap, the side-metal/top-gap window,
    and the bulk-band regions. These are global energy windows.
    Red and black dots in (b) mark $E_F=0.30$ and $0.60$.
    (c) Layer Hall response at these two energies, with its cumulative
    sum in the inset; $l=0$ is the top layer.
    Panels (b,c) use a $z$-open, in-plane-periodic slab with $L_z=60$;
    their Hall responses are in units of $e^2/h$.
    (d,e) LDOS at $E_F=0.30$ and $0.60$ for the same ribbon as (a).}
    \label{fig:side_metal}
\end{figure*}

In the nanoribbon spectrum shown in Fig.~\hyperref[fig:side_metal]{6(a)},
the common facet gap occupies
$|E|\lesssim0.1$ (pale blue). For $0.1\lesssim|E|\lesssim0.5$
(cream), the side facets become metallic while the top facet remains
gapped; the bulk bands appear at $|E|\gtrsim0.5$ (gray).
States with substantial upper-hinge weight remain visible beyond the
side-facet gap, alongside propagating side-facet states.
Because the bottom surface remains metallic, the common facet gap
does not imply a gap of the full ribbon.

The accompanying change in spatial distribution is evident in the
LDOS maps in Figs.~\hyperref[fig:side_metal]{6(d,e)}.
At $E_F=0.30$, within the side-metal/top-gap window, the spectral
weight is concentrated near the side and bottom boundaries and the
upper hinges. At $E_F=0.60$, substantial weight also extends into
the interior, reflecting the bulk states at this energy.

Despite the appearance of side-facet states, the corresponding slab
retains an intrinsic Hall response close to $e^2/h$ throughout the
side-metal/top-gap window, as shown in Fig.~\hyperref[fig:side_metal]{6(b)}.
The intrinsic Hall response is calculated using the Kubo formula.
The layer-resolved response in Fig.~\hyperref[fig:side_metal]{6(c)}
is concentrated near the magnetic top surface at $E_F=0.30$,
with a total of $e^2/h$ within numerical precision.
Upon entering the bulk bands, the total becomes energy dependent and
noninteger, reaching approximately $0.76\,e^2/h$ at $E_F=0.60$.

This coexistence of side-facet states and a unit Hall response is
consistent with the Hall neutrality of the nonmagnetic side facet.
Away from the magnetic top boundary, the independent side-facet
Hamiltonian obeys
$H_{\rm side}^{*}(k_y,k_z)=H_{\rm side}(-k_y,-k_z)$.
Time-reversed states have equal occupations and opposite Berry
curvatures, giving
\begin{equation}
\sum_n\int_{\rm SBZ}\!\frac{d^2k_\parallel}{(2\pi)^2}\,
f_{n\bm k_\parallel}\Omega_n^{\rm side}(\bm k_\parallel)=0 .
\label{eq:side_hall_neutral}
\end{equation}
The side-facet Hall response therefore vanishes even when its bands
are partially occupied \cite{Xiao2010Berry}.
Here time reversal refers to the independent side-facet Hamiltonian;
the magnetic top boundary breaks this symmetry in the full ribbon.

The metallic side facet nevertheless has no insulating Chern number
at $E_F$. The unit intrinsic Hall response found here therefore does
not extend the Chern-difference argument of Eq.~(\ref{eq:mismatch})
beyond the common facet gap.
The finite-device Hall response is examined separately through the
dephasing-dependent transport in Sec.~\ref{sec4}.

\section{Surface-potential detuning and disorder}
\label{app:bottom_disorder}

\begin{figure}[t]
\centering
\includegraphics[width=\columnwidth]{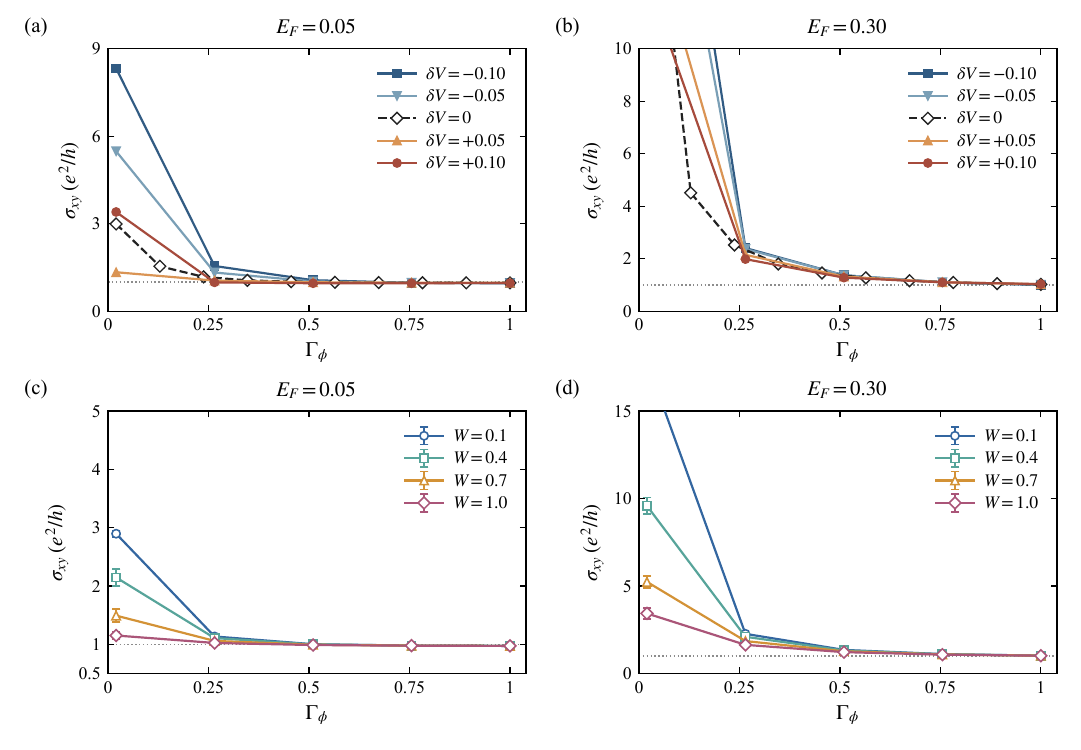}
\caption{Hall conductivity under (a,b) uniform bottom-surface
potential detuning and (c,d) bottom-surface Anderson disorder in the
$240\times80\times11$ six-terminal device. The left and right columns
correspond to $E_F=0.05$ and $0.30$, respectively. The values of $\delta V$
and $W$ are indicated in each panel. Dashed curves in (a,b) reproduce the
original $\delta V=0$ data. In (c,d), symbols show the mean over 10 independent
disorder realizations, and error bars show one sample standard deviation.
Lines connect calculated points; dotted horizontal lines mark
$\sigma_{xy}=e^2/h$.}
\label{fig:bottom_disorder}
\end{figure}

The metallic-QAH mechanism combines a Hall-active top facet with a
conducting, approximately Hall-neutral bottom facet.
In our implementation of the spinless Fu model \cite{Fu2011TCI}, the
orbital mass $mL_z$ is confined to the top surface, with $L_z=\tau_y$ acting
in the $(p_x,p_y)$ doublet. At $\bar M$, $L_z$ is the only
momentum-independent term in this doublet that preserves $C_4$ and breaks
time reversal. A perturbation with these two properties therefore enters
the surface theory through $mL_z$ at leading order. An out-of-plane
magnetization has the required symmetry.

In an electronic TCI with spin--orbit coupling, the exchange perturbation
acts in the full spin-orbital Hilbert space. Its projection onto the
surface states determines whether it produces a $C_4$-preserving mass.
Surface-confined magnetic
doping or magnetic proximity offers a possible route to spatially selective
time-reversal breaking. Experimental precedents include
gapped and gapless Dirac states on different terminations of half-magnetic
MnBi$_8$Te$_{13}$ \cite{Lu2021halfmagnetic}, and semimagnetic TI
heterostructures with one surface gapped by magnetic doping and the other
nonmagnetic and gapless \cite{mogi2022experimental}. These results support
surface-selective time-reversal breaking. In SnTe, proximity to EuS induces
surface magnetism and a hysteretic anomalous Hall effect
\cite{Assaf2015SnTeEuS}, while magnetic doping of TCI thin films is
predicted to yield integer QAH phases \cite{Fang2014largeChern}.
The mass magnitude, side-facet spectrum, and residual time-reversal
breaking on the side and bottom facets depend on the material.

The two unperturbed surface QBTs lie at different energies, as shown in
Fig.~\hyperref[fig1]{1(b)}. The potentials $V_{\rm top}\simeq-1$ and
$V_{\rm bottom}\simeq+1$ compensate this model-specific offset and align
the QBT energies. Their magnitude and opposite signs reflect this offset
rather than a requirement of symmetry or topology. Independent control
of the top- and bottom-surface carrier densities has been demonstrated
in dual-gated TI devices \cite{Xu2016dualGate}.

To test whether the near-unit Hall response requires exact surface-potential
alignment, we fix $V_{\rm top}$ and set
$V_{\rm bottom}=-V_{\rm top}+\delta V$, with $\delta V=\pm0.05,\pm0.10$.
The uniform scalar shift acts only on the outermost bottom bilayer;
all other device parameters remain as in Sec.~\ref{sec4}.
Figure~\hyperref[fig:bottom_disorder]{7(a,b)} shows the Hall response at
$E_F=0.05,0.30$ for different dephasing strengths.
The $\delta V=0$ curves reuse the original data in Fig.~\hyperref[fig4]{4}.
At the strongest dephasing studied, $\sigma_{xy}$ is nearly unchanged
from the corresponding zero-detuning value and remains close to $e^2/h$,
while $\sigma_{xx}$ remains finite. Thus, the near-unit Hall
response persists without exact surface-potential alignment over the
tested detuning range.

We introduce Anderson disorder on the metallic bottom surface of the
$240\times80\times11$ six-terminal device by adding
\begin{equation}
H_{\rm dis}=\sum_{x,y}\bm c^\dagger_{x,y,0}
\bigl(u_{xy}\mathds{1}_4\bigr)\bm c_{x,y,0},
\qquad u_{xy}\in[-W/2,W/2),
\label{eq:bottom_disorder}
\end{equation}
where $z=0$ denotes the outermost bottom bilayer and $\bm c_{x,y,0}$
contains its four orbital--sublattice components. The potentials are drawn
independently from a uniform distribution; the same real value acts on all
four components of each cell. This term preserves spinless time reversal,
$\mathcal T=K$, although individual realizations generally break $C_4$.
The full device already breaks time reversal through its top-surface orbital
mass. Other Hamiltonian parameters, physical contacts, and the
bottom-and-side virtual-probe configuration remain as in Sec.~\ref{sec4}.

We consider $W=0.1,0.4,0.7,1.0$, $E_F=0.05,0.30$, and
$0.02\leq\Gamma_\phi\leq1$ in the Hamiltonian's energy units.
Ten independent normalized random fields are reused across the scan,
with amplitudes scaled by $W$. Figure~\hyperref[fig:bottom_disorder]{7(c,d)}
shows
the mean Hall conductivity from the finite-device tensor conversion
in Sec.~\ref{sec4}; error bars denote the sample standard deviation.
For both energies, at the strongest dephasing studied, the mean Hall
conductivity is nearly unchanged across the tested disorder strengths.
It remains close to $e^2/h$, while $\sigma_{xx}$ remains finite.
At $E_F=0.30$, this near-unit Hall response coexists with propagating
side-facet states (Appendix~\ref{app:side_metal}).

Hall neutrality and metallicity are distinct stability requirements.
Uniform scalar detuning preserves $C_4$ and time reversal without splitting
the doublet at $\bar M$ (Appendix~\ref{app:ricemele}), but changes band
alignment and carrier density. Breaking $C_4$ removes the QBT protection
\cite{Fu2011TCI}. Lowering $C_4$ to $C_2$, for example by uniform strain
or nematic order, splits the winding-two QBT into two Dirac points
\cite{Sun2009QBCP}; further symmetry breaking can gap them. As long as
time reversal survives, the isolated bottom facet remains intrinsically
Hall neutral. A gap at the QBT energy removes its conducting channel only
when it contains $E_F$; the working energies lie $0.05$ and $0.30$ above
the unperturbed bottom QBT. Within the common top- and side-facet gap,
the Chern mismatch supports a chiral hinge channel provided the adjacent
facet gaps and their Chern mismatch remain intact.

Short-range repulsion can favor a time-reversal-preserving nematic state
or a time-reversal-breaking QAH state \cite{Sun2009QBCP}. The nematic
state splits the QBT without a full gap and preserves bottom-facet Hall
neutrality. QAH order opens a gap at the QBT energy; at charge neutrality,
its weak-coupling gap is exponentially small \cite{Sun2009QBCP}.
Let $\Delta_{\rm int}$ denote the induced half-gap and
$\mu_b=E_F-E_{\rm QBT}$ the chemical potential relative to the bottom QBT.
If such a gap forms and $|\mu_b|>\Delta_{\rm int}$, the bottom facet remains
metallic but acquires a nonquantized Hall contribution. At fixed nonzero
$\mu_b$, this correction vanishes as $\Delta_{\rm int}\to0$.
If $|\mu_b|<\Delta_{\rm int}$, the bottom facet becomes insulating and QAH
order contributes an integer Hall conductance, changing the total response.
A near-unit Hall response may therefore persist under QBT splitting or
a weak interaction-induced gap. This requires a conducting bottom facet
with a negligible additional Hall contribution and an intact Hall-active
top facet. For a weak QAH mass, $\Delta_{\rm int}\ll|\mu_b|$ gives a small
bottom-surface Hall correction.

\bibliography{main}

\end{document}